\documentclass[twocolumn,preprintnumbers,amsmath,amssymb]{revtex4}
\usepackage{graphicx} 
\usepackage{setspace} 
\usepackage{dcolumn} 
\usepackage{bm} 
\usepackage{natbib}
\usepackage{adjustbox}
\usepackage{hyperref}
\hypersetup{colorlinks=true,linkcolor=blue,citecolor=blue,urlcolor=blue}
\usepackage{epsfig}
\usepackage{siunitx}
\usepackage{amsmath}
\usepackage{graphicx}
\usepackage{multirow}
\begin{document}
\title{Direct utilization of uncontrolled-combustion rice husk ash as a clinker-reducing filler in Portland cement}

\author{Mohammad Irshad Ansari$^a$}
\author{Ashutosh Kumar$^a$,\footnote{Email: ashutosh@iitbhilai.ac.in}}
\author{Rajiv Prakash$^a$,\footnote{Email: rajivprakash@iitbhilai.ac.in}}
\affiliation{Functional Materials Laboratory, Department of Materials Science and Metallurgical Engineering, Indian Institute of Technology Bhilai, Chhattisgarh 491002, India}

\date{\today}
\begin{abstract}
Rice husk ash (RHA) produced under uncontrolled combustion conditions is widely available, but its direct use in cement remains uncertain because high-temperature exposure can transform reactive amorphous silica into poorly reactive crystalline phases. Here, as-received industrial RHA was incorporated into ordinary Portland cement at 5--30~wt.\% without additional thermal or chemical treatment. X-ray fluorescence revealed 69.6~wt.\% SiO$_2$ and a loss on ignition of 11.75\%, while X-ray diffraction identified cristobalite and quartz, indicating the presence of less-reactive crystalline silica in the ash. Increasing RHA content increased normal consistency from 28.0 to 38.0\%, insoluble residue from 2.8 to 16.43\%, and 28-day water absorption from 2.73 to 20.36\%, while reducing 28-day compressive strength from 46.44~MPa for OPC to 31.80~MPa at 30~wt.\% RHA. Notably, the 25~wt.\% composition retained a compressive strength of 35.41~MPa, close to the value predicted from simple clinker dilution. With superplasticizer (SP), the composition containing 30~wt.\% RHA attained a compressive strength of 37.75~MPa, accompanied by a reduction in water absorption from 20.36 to 13.5\%. The observed strength retention is consistent with a substantial filler contribution, with a possible limited contribution from the reactive fraction of RHA. Electrical measurements revealed substantially higher wet-state resistivity for OR25 than OPC, whereas their resistivities became comparable following thermal drying, highlighting the role of moisture-assisted ionic transport. These results demonstrate the potential of uncontrolled-combustion RHA as a clinker-reducing filler where the associated mechanical performance and water-absorption characteristics are acceptable.\\
\end{abstract}

\maketitle
\section{Introduction}
The decarbonization of cement production is primarily being pursued through reducing Portland clinker consumption and developing alternative binder chemistries. Among these approaches, clinker substitution with supplementary cementitious materials (SCMs) has attracted considerable industrial attention because it can be implemented within existing cement manufacturing infrastructure, standards, and supply chains~\cite{environment2018eco, chaudhury2023low, barbhuiya2024decarbonising}. Ordinary Portland cement (OPC) typically contains approximately 95--97 wt\% clinker and 3--5 wt\% gypsum, while the cement industry contributes approximately 7--8\% of global anthropogenic CO$_2$ emissions, largely associated with limestone calcination and the energy-intensive production of clinker~\cite{he2019comparison}. With continuing urbanization and infrastructure development, particularly in rapidly developing countries such as India, cement demand is expected to remain high, making the availability of locally sourced and scalable SCMs an important constraint on further decarbonization.\\
Established SCMs, including fly ash (FA), ground-granulated blast-furnace slag (GGBS), silica fume, limestone, calcined clay, metakaolin, and natural pozzolans, can reduce clinker consumption, production cost, and associated CO$_2$ emissions while maintaining compatibility with Portland cement chemistry~\cite{juenger2015recent, skibsted2019reactivity, nicoara2020end, snellings2016assessing, von2020understanding}. Their incorporation can enhance long-term strength and durability through physical filling and, for reactive SCMs, pozzolanic reactions that consume portlandite and generate additional calcium-silicate-hydrate (C-S-H), thereby refining the pore structure~\cite{nicoara2020end, fode2023effects, juenger2015recent}. However, the effectiveness of SCMs depends strongly on their chemical composition, mineralogy, fineness, reactivity, and replacement level~\cite{nedunuri2020microstructural, xie2018unified, vaivciukyniene2024production}. Excessive clinker replacement can compromise early-age performance because clinker dilution is not immediately compensated by the slower pozzolanic reaction~\cite{vaivciukyniene2024production, fode2023effects, knight2023optimizing}. For example, Rahla~\textit{et al.} reported that binary concrete systems could accommodate approximately 40\% GGBS, 20\% FA, and 5\% silica fume, although the optimum replacement level depends on the specific SCM and performance requirements~\cite{rahla2019comparative}.\\
The increasing demand for alternative SCMs has shifted attention toward abundant mineral and waste resources. In particular, calcined clay-limestone systems have emerged as an important low-carbon cement technology because clay and limestone are more widely distributed than industrial by-products such as FA and GGBS. Limestone calcined clay cement (LC3), for example, can reduce clinker consumption by approximately 50\% while maintaining suitable mechanical and physical properties~\cite{scrivener2018calcined}. More broadly, recent research has explored construction and demolition waste, waste glass, biomass ashes, marble powder, brick waste, and other locally available residues as potential SCMs or cementitious fillers~\cite{snellings2023future, matos2025binary, moreno2021laboratory}. Such approaches are particularly attractive in regions where the availability of conventional SCMs is becoming increasingly constrained.\\
Rice husk ash (RHA) is a promising agricultural-residue-derived SCM because rice husk contains approximately 15--20\% silica by mass. Under controlled combustion conditions, typically below approximately \SI{700}{\celsius}, this silica can be predominantly retained in an amorphous form with high pozzolanic reactivity~\cite{siddika2021state, solomon2023rice}. The reactive silica in RHA can participate in pozzolanic reactions with portlandite, promote secondary C-S-H formation, and refine the pore structure of cementitious materials~\cite{siddika2021state, solomon2023rice}. Consequently, controlled-combustion RHA has demonstrated considerable potential for improving the mechanical and durability properties of cement-based materials. Zhang \textit{et al.} reported an increase in compressive strength from 82 to 108 MPa in an engineered cementitious composite containing RHA, silica fume, and superplasticiser~\cite{zhang2020eco}. Similarly, Liu \textit{et al.} achieved a compressive strength of 130.3 MPa in an ultra-high-strength cementitious system incorporating RHA, silica fume, and superplasticiser~\cite{liu2024influence}. These studies demonstrate the potential of RHA when its combustion and processing conditions are carefully controlled. However, the properties of RHA are highly sensitive to its combustion history. Most studies on RHA-modified cement have focused on ashes produced under controlled combustion conditions to preserve amorphous silica. However, a substantial fraction of RHA generated under industrial and agricultural conditions originates from uncontrolled combustion of rice husk as boiler fuel or from open burning. Such combustion can produce ash with heterogeneous mineralogy, variable residual-carbon content and reduced pozzolanic reactivity. At elevated temperatures, amorphous silica can crystallize into less-reactive polymorphs, such as cristobalite and tridymite~\cite{xu2012microstructure}. Consequently, the direct utilization of such industrial RHA and the mechanisms governing its performance in cementitious systems remain insufficiently established.\\
The present work addresses this gap by systematically investigating as-received industrial RHA at replacement levels of 5--30~wt.\% in OPC without additional thermal or chemical treatment. The influence of RHA incorporation on the structural, microstructural, physicochemical and mechanical properties of cement composites is investigated with and without superplasticizer (SP). A simple linear 
dilution baseline is employed to contextualize the compressive strength of the composites, while electrical resistivity and impedance measurements provide complementary information on moisture-assisted ionic transport. The objective is to establish the performance trade-offs associated with the direct utilization of uncontrolled-combustion RHA as a clinker-reducing filler.\\
\section{Experimental Details}
\subsection{Raw Materials}
Ordinary Portland cement (OPC-43 grade) used in the present study was obtained from JK Lakshmi Cement Works, Ahiwara, Durg, India. Industrial rice husk ash (RHA), generated under uncontrolled combustion conditions, was collected from Sita Oil Refinery, Karanja, Bhilai, India. Standard sand of Grades 1, 2 and 3, with particle sizes of 1--2~mm, 0.5--1~mm and below 0.5~mm, respectively, was used for preparing mortar specimens in accordance with IS~650:1991. A polycarboxylate ether (PCE)-based superplasticizer (AuraMix-300, Fosroc) was used as a water-reducing admixture.\\
The chemical composition of RHA, OPC and OR25 are presented in Table~\ref{tab:Chemical composition of OPC (43-grade), RHA and OR25}. The percentage of chemical composition of OPC is found to be consistent with the Indian standard code (IS: 8112:1989). RHA contains 69.6~wt.\% SiO$_2$ as its major constituent, with a loss on ignition (LOI) of 11.75\%. Incorporation of 25~wt.\% RHA increases the SiO$_2$ content of the cement blend from 19.8 to 33.24~wt.\%, accompanied by a reduction in CaO content from 59.42 to 44.02~wt.\%.\\
\begin{figure}
    \centering
    \includegraphics[width=1.0\linewidth]{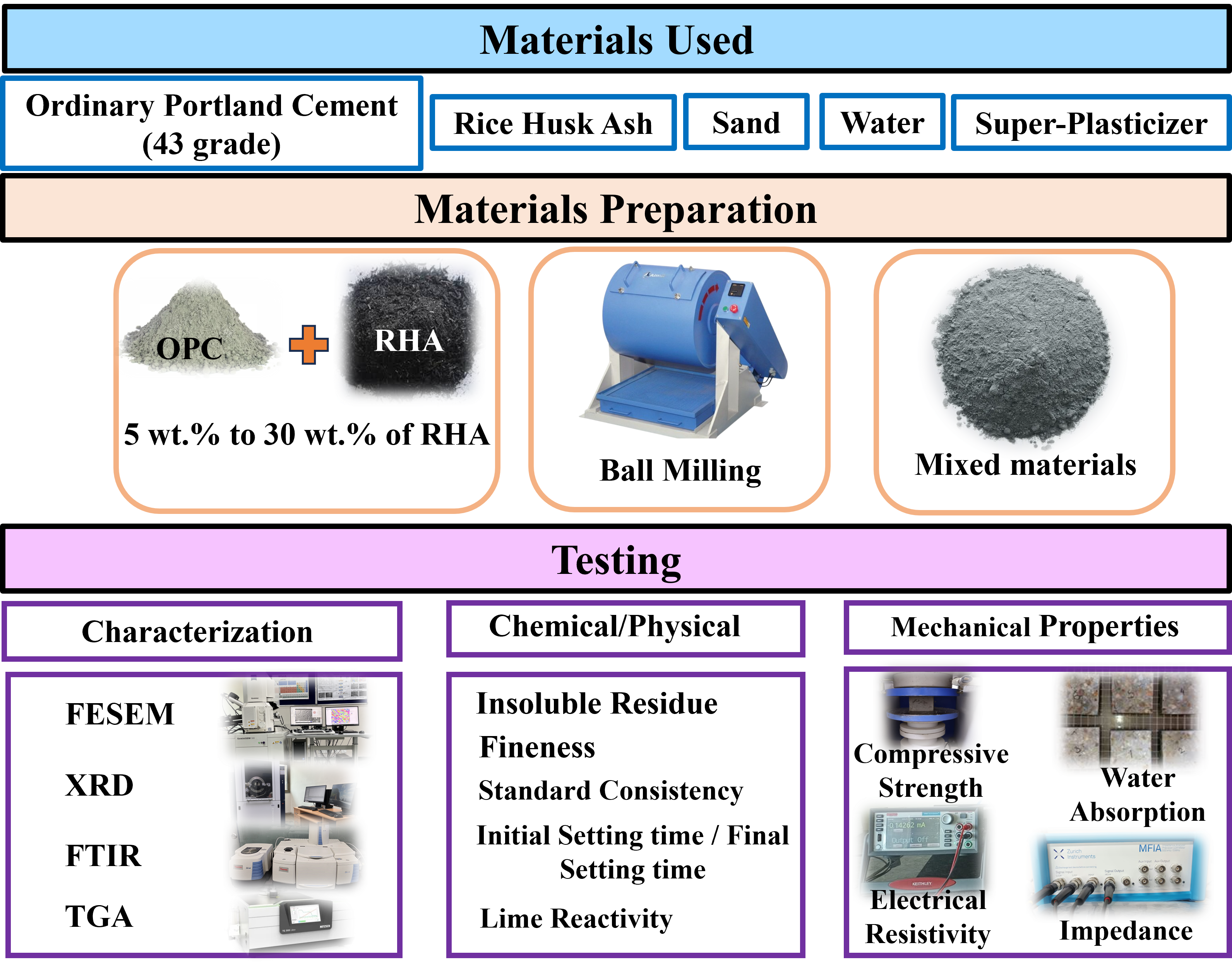}
    \caption{Schematic Presentation of materials, preparation of materials, characterization and testing.}
    \label{fig1}
\end{figure}
\begin{table*}[htbp]
\centering
\caption{Chemical composition of OPC (43-grade), RHA and OR25}
\label{tab:Chemical composition of OPC (43-grade), RHA and OR25}
\begin{tabular}{cccccccc}
\hline
Chemical Composition (\%)    & CaO   & SiO$_2$    & Al$_2$O$_3$   & MgO   & Fe$_2$O$_3$   & SO$_3$   & LOI \\
\hline
OPC    & 59.42  & 19.8   & 5.7    & 5.02   & 3.48   & 1.96   & 2.63 \\
RHA    & 5.6    & 69.6   & 9.84    & 1.41   & 0.8   & 0.05   & 11.75 \\
OR25   & 44.02  & 33.24  & 7.92    & 3.84  & 2.56   & 1.45   & 5.56 \\
\hline
\end{tabular}
\end{table*}
\subsection{Materials Preparation}
RHA-based cement composites were prepared by partially replacing OPC with 5, 10, 15, 20, 25 and 30~wt.\% RHA, with respect to the total binder mass. The dry powders were blended using a ball mill (Aimil, AIM441, 5~kg capacity) at 30~rpm for 15~min to obtain a homogeneous mixture. Mortar specimens were prepared using a binder-to-sand mass ratio of 1:3. The resulting compositions were designated as OPC, OR5, OR10, OR15, OR20, OR25 and OR30, corresponding to RHA contents of 0--30~wt.\%, respectively. An additional series of specimens was prepared using SP dosages of 0.5--3.0\% (wt.\% of water). The mix proportions of the cement paste and mortar specimens are presented in Table~\ref{tab:Mix proportion of sample}. Fig.~\ref{fig1} illustrates the overall experimental methodology.\\
\subsection{Characterization and Testing methods}
The structural characterization of OPC, RHA, OPC-RHA (OR) and OPC+RHA+SP composites was carried out using X-ray diffractometer (Bruker D8 Advance A25) over 2$\theta$ range of 5$^\circ$-70$^\circ$ with a step size of 0.01$^\circ$ using Cu-K$_\alpha$ ($\lambda$=1.5406 $\AA$) radiation. The surface morphology of RHA and modified cement composites was carried out using Scanning electron microscopy (SEM, ZEISS EVO 15). Fourier transform infrared (FTIR) spectroscopy (Thermo fisher, FT-IR Spectrometer) was used for the investigation of the functional groups and hydration products over the range of 400- 4000 cm$^{-1}$. Insoluble residue (IR) was calculated by dissolving cement into hydrochloric acid (HCl). Chemical composition of OPC, RHA, and OR25 was carried out using X-ray fluorescence (XRF, ARL 9900 Series). Lime reactivity test was performed on a cube of 5 cm side. Fineness and residue were calculated using 90 $\mu$m and 45 $\mu$m Indian standard sieves. Specific surface area (SSA) of OPC and OR was determined using Blaine air permeability apparatus. Vicat appratus was used to determine the Normal consistency (NC), Initial setting time (IST) and Final setting time (FST) of OPC, OPC+RHA, and OPC+RHA+SP composites, according to the Indian standard code 269:2015 \cite{is1991specification}. Cubes of 7.06 cm side specimens were cast using automatic vibrating machine for compaction, and compressive test was performed after 3, 7 and 28 days of curing age using a compression testing machine (CTM, ACTM-1000 KN). Electrical resistivity ($\rho$) was measured using a two-terminal configuration (Keithley SMU 2450) on cement paste specimens of dimensions $4.064\times2.54\times1.52$~cm$^3$, with embedded copper-mesh electrodes. The apparent electrical resistivity was calculated using
\begin{equation}
\rho = R\frac{A}{L},
\label{eq:resistivity}
\end{equation}
where $R$ is the measured resistance, $A$ is the effective cross-sectional area perpendicular to the 
current flow and $L$ is the electrode separation. Temperature-dependent electrical measurements were 
performed under an applied voltage of $\pm20$~V. Room-temperature impedance measurements were carried 
out over a frequency range of 1~Hz--5~MHz using an AC excitation amplitude of 1~V. Mass loss behavior was measured using thermo-gravimetric analyzer (Netzsch TG 209 F3-TGA). Water absorption was calculated using below equation to immersion of pristine and modified cement composites cube with and without SP for 24 hours.
\begin{equation}
\text{Water Absorption (\%)} = \frac{W_s-W_d}{W_d}\times100
\end{equation}
Where, W$_s$ is the saturated mass of the cube and W$_d$ is the mass of dry cube recorded.
\section{Results and discussion}
\subsection{Structural Characterization}
\subsubsection{X-ray Diffraction Analysis}
\begin{figure*}
    \centering
    \includegraphics[width=0.9\linewidth]{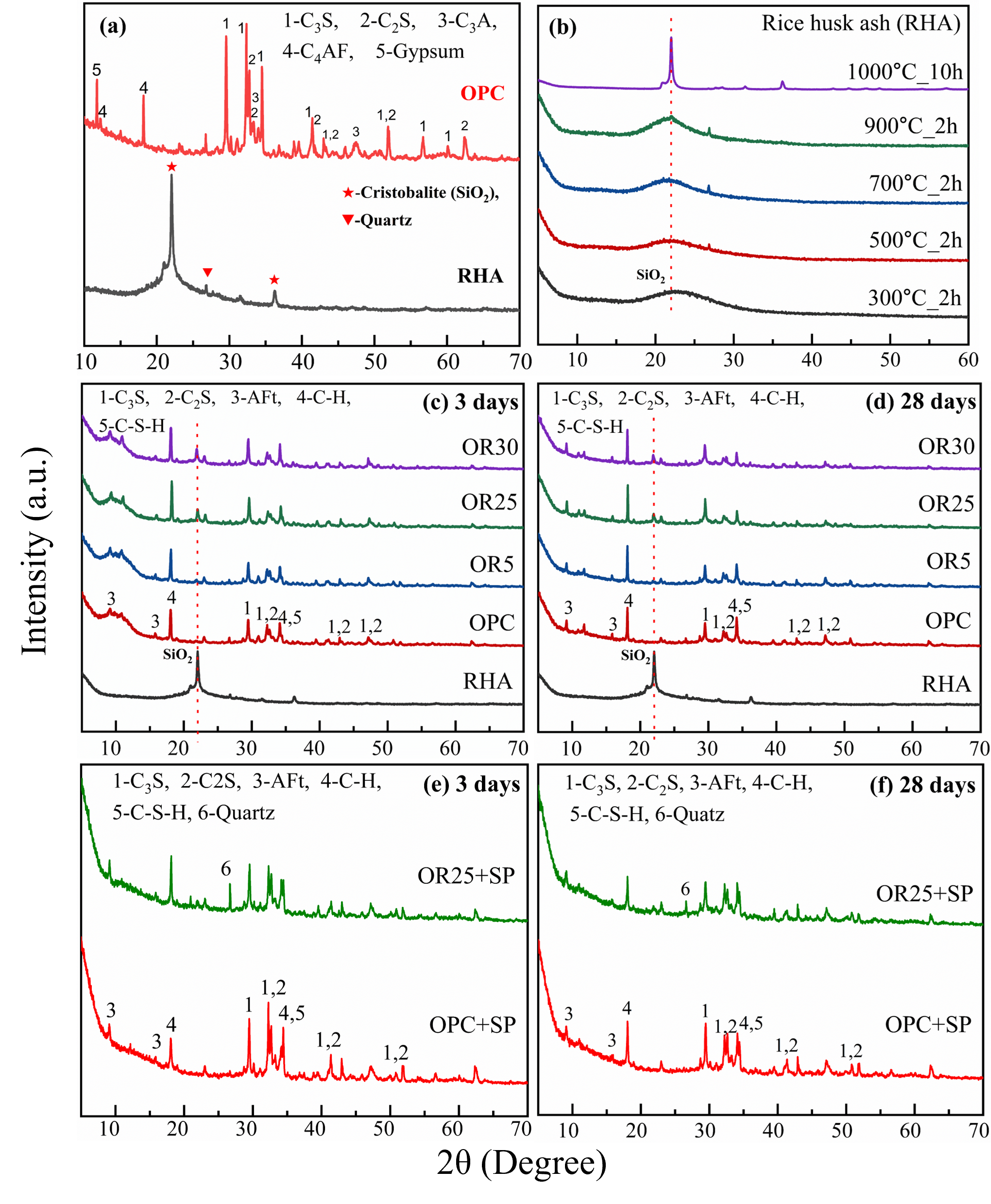}
    \caption{XRD patterns of (a) anhydrous OPC and industrial RHA, (b) rice husk subjected to different thermal treatment temperatures, (c,d) OPC, OR5, OR25 and OR30 without SP after 3 and 28 days of curing, respectively, and (e,f) OPC and OR25 with SP after 3 and 28 days of curing, respectively.}
    \label{fig2}
\end{figure*}

Fig.~\ref{fig2}(a) presents the XRD pattern of RHA and unhydrated OPC(43-grade) raw materials. RHA exhibits prominent diffraction peaks at $2\theta = 22^\circ$ , 26.6$^\circ$ and 37$^\circ$, indicating the presence of cristobalite silica and quartz. Xu \textit{et al.} reported that silica predominantly 
remains amorphous at combustion temperatures up to 600~$^\circ$C, whereas the appearance of sharp diffraction peaks at 800~$^\circ$C indicates the crystallization of silica~\cite{xu2012microstructure}.
In OPC powder, diffraction patterns associated with tri-calcium silicate (alite, C$_3$S), di-calcium silicate (belite, C$_2$S), tri-calcium aluminate (aluminate, C$_3$A), tetra-calcium alumino ferrite (ferrite, C$_4$AF) and gypsum were observed. \\ 
To understand the influence of thermal treatment on the crystallization of silica, rice husk was subjected to different temperatures ranging from 300 to 1000~$^\circ$C, and the corresponding XRD patterns are presented in Fig.~\ref{fig2}(b). The diffraction pattern obtained at 1000~$^\circ$C resembles that of the industrial RHA, particularly the reflections at $2\theta=22^\circ$, 26.6$^\circ$ and 37$^\circ$, associated with cristobalite and quartz. This observation suggests substantial thermal exposure during industrial combustion, although the actual combustion temperature cannot be established from the diffraction patterns alone.\\
Fig.~\ref{fig2}(c,d) presents the XRD patterns of OPC and RHA-containing composites after 3 and 28 days of curing. The diffraction patterns exhibit reflections associated with residual clinker phases, including C$_3$S and C$_2$S, together with hydration products such as ettringite (AFt) and portlandite (CH). The poorly crystalline C-S-H phase contributes predominantly to broad and overlapping diffraction features. The incorporation of RHA is reflected by an additional cristobalite peak near $2\theta=22^\circ$, whose intensity increases with RHA content at both curing ages. The persistence of this reflection after 28 days indicates the retention of crystalline silica within the hydrated matrix.\\
Fig.~\ref{fig2}(e-f) depicts the XRD pattern for superplasticizer added OPC+RHA composites after 3 and 28 days of curing age. A sharp, prominent diffraction peak at $2\theta$ = 26.6$^\circ$, corresponding to the (101) plane of crystalline quartz (SiO$_2$), was observed in the SP-added OPC+RHA cement composites, where it remained suppressed in the non-SP cement composites. The remaining peaks were observed to be the same as in the non-SP composites. The more prominent quartz reflection in the SP-containing composites may arise from differences in particle dispersion, specimen preparation or relative phase intensities. However, the presence of similar hydration phases in both series suggests that SP primarily modifies the dispersion and hydration environment rather than introducing additional crystalline phases~\cite{hamada2025impact,samarajeewa2026rice}.\\
\subsubsection{Microstructural analysis}
\begin{figure*}
    \centering
    \includegraphics[width=1.0\linewidth]{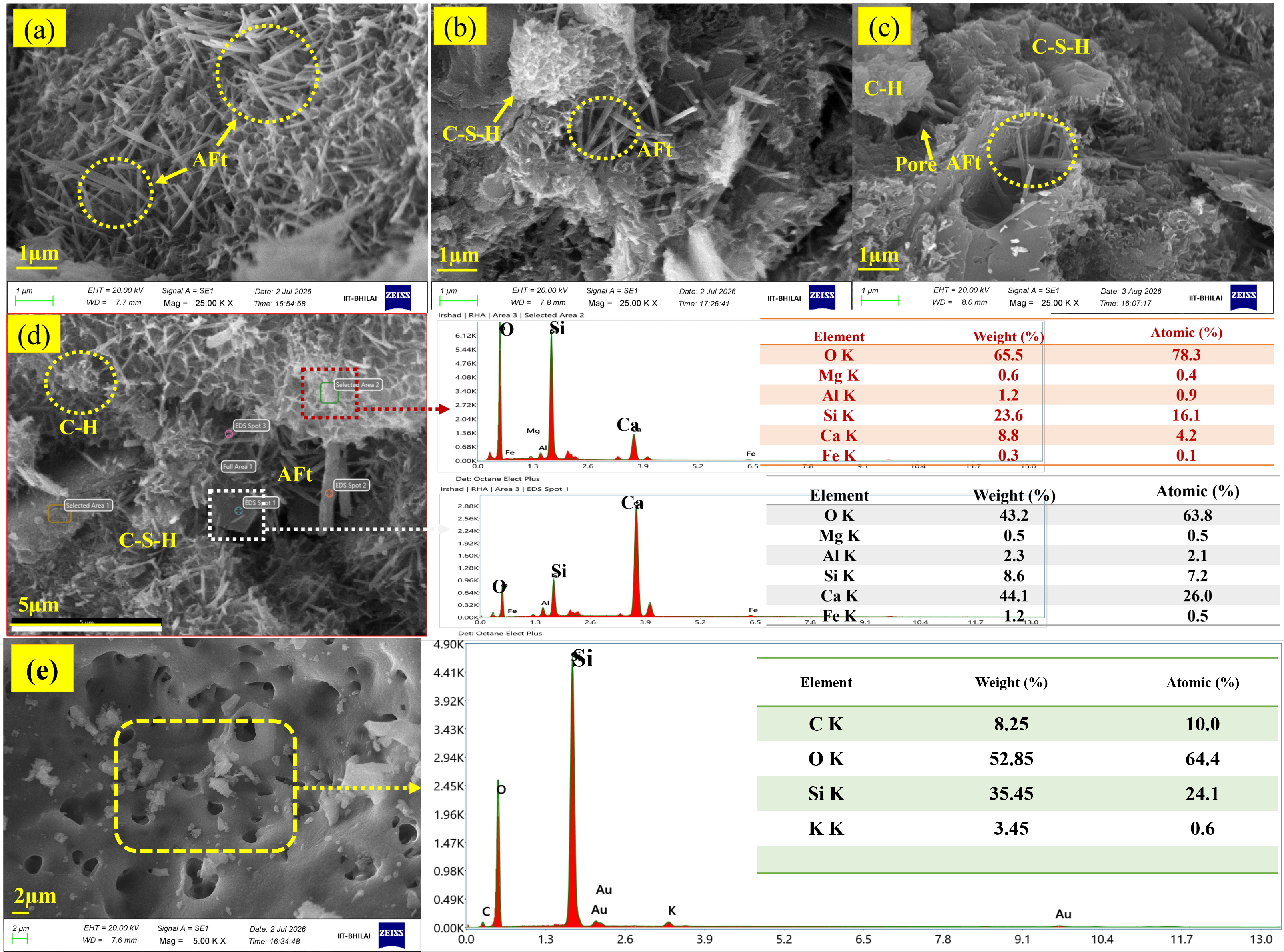}
    \caption{Microstructural analysis of OPC (a,c) and OR25 (b,d) after 3 days and 28 days of curing age, and EDS analysis of OR25 (d) after 28 days of curing, (e) Micro structural morphology and EDS of RHA. }
    \label{fig3}
\end{figure*}

The surface morphology and elemental composition of OPC and OR25 after 3 and 28 days of curing are presented in Fig.~\ref{fig3}(a--d), while those of RHA are shown in Fig.~\ref{fig3}(e). The microstructure of OPC exhibits needle-like and plate-like morphologies consistent with ettringite and portlandite, together with gel-like hydration products. In contrast, OR25 exhibits a more heterogeneous microstructure comprising irregular and porous regions associated with RHA incorporation. The EDS spectra obtained from selected regions of OR25 reveal variations in Ca, Si and Al concentrations, 
indicating the coexistence of Ca-rich hydration products and Si-rich regions associated with RHA particles.\\
The irregular and porous morphology of RHA (Fig.~\ref{fig3}(e)) is expected to contribute to the 
increased water demand observed in the RHA-containing composites. The EDS analysis reveals the presence of Si (35.45~wt.\%), O (52.85~wt.\%), C (8.25~wt.\%) and K (3.45~wt.\%). The predominance of Si and O is consistent with the silica-rich composition of RHA, whereas the presence of C and K may be associated with residual carbon and inherent plant minerals, respectively.\\
\begin{figure*}
    \centering
    \includegraphics[width=0.8\linewidth]{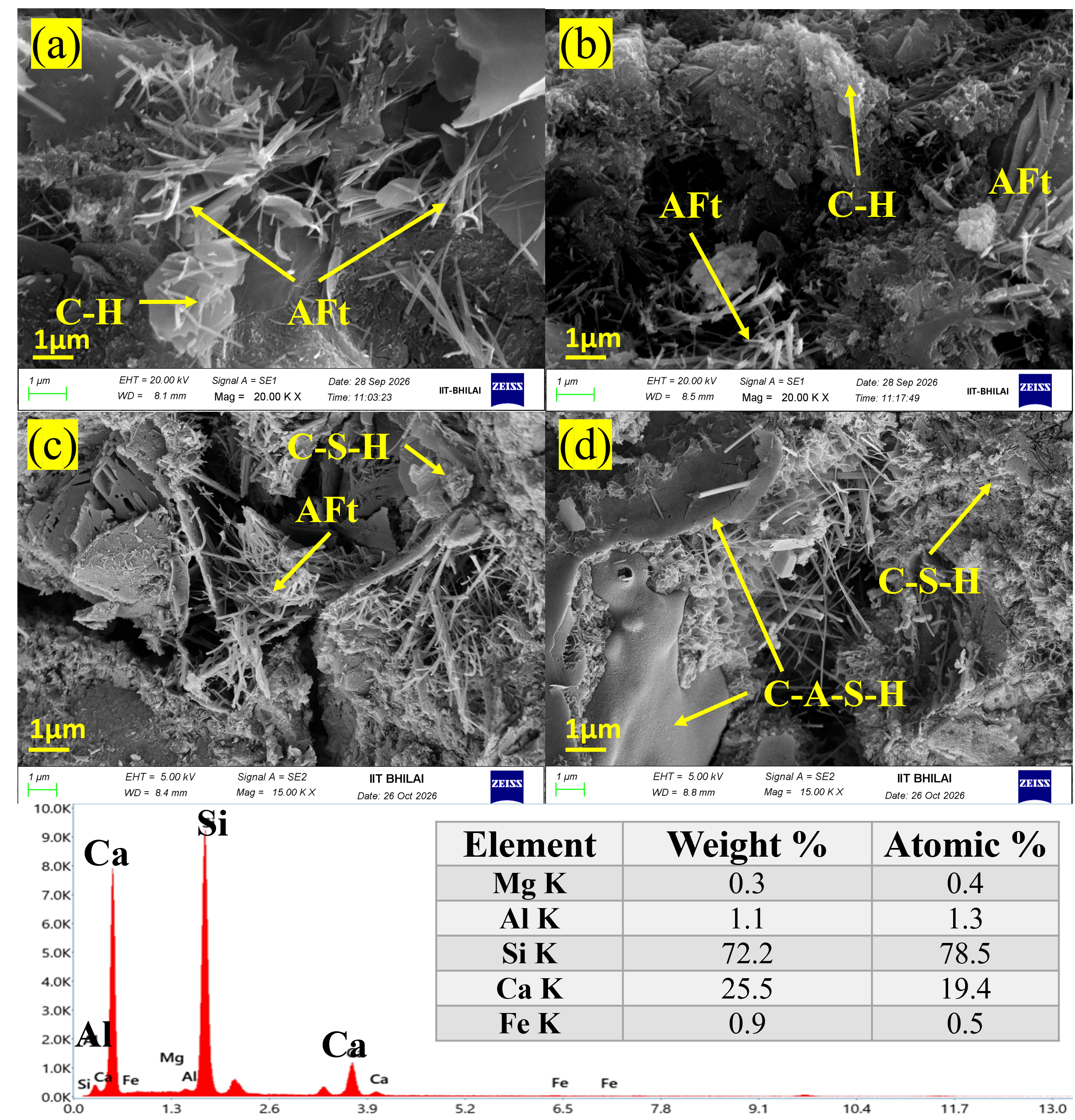}
    \caption{Microstructural analysis of OPC+SP (a,c) and OR25+SP (b,d) after 3 days and 28 days of curing age, and EDS analysis of OR25+SP.}
    \label{fig4}
\end{figure*}
Fig.~\ref{fig4}(a--d) presents the microstructure of OPC and OR25 containing SP after 3 and 28 days of curing. Compared with the composites without SP, the SP-containing specimens exhibit a relatively compact microstructure with improved particle dispersion. The dispersing action of SP may reduce localized particle agglomeration and facilitate a more homogeneous distribution of hydration products~\cite{ullah2025synergistic}. Considering the crystalline nature of the RHA, the observed microstructural improvement is more appropriately associated with reduced water demand and improved 
particle packing, with a possible contribution from the reactive fraction of RHA.\\ 
\begin{figure*}
    \centering
    \includegraphics[width=1.0\linewidth]{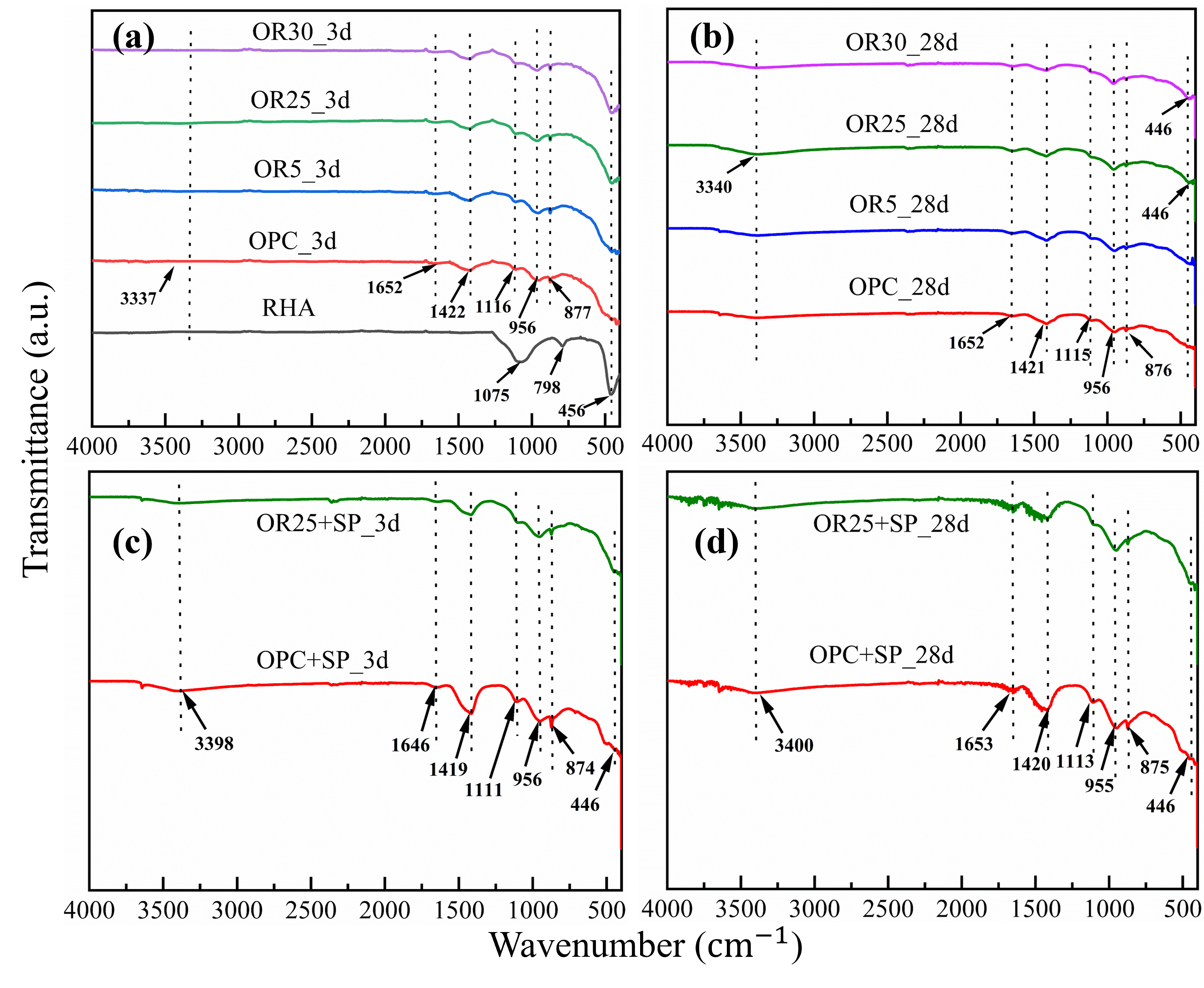}
    \caption{FTIR analysis for OPC, OR5, OR25 and OR30 (without SP) (a) 3 days curing, (b) 28 days curing, and OPC and OR25, with SP (c) 3 days curing, (d) 28 days curing.}
    \label{fig5}
\end{figure*}
%
%
%
\subsubsection{FTIR Analysis}
Fig.~\ref{fig5}(a-b) shows the FTIR spectra of RHA, OPC, OR5, OR25 and OR30; and the same for SP added OPC and OR25 after 3 and 28 days of curing age is presented in Fig.~\ref{fig5}(c-d). The spectra exhibits the characteristics band associated with cement hydration and cristobalite phase of RHA. The broad absorption band in the range of 3200--3650~cm$^{-1}$ is associated with O--H stretching vibrations, whereas the band near 1580--1650~cm$^{-1}$ corresponds to the H--O--H bending vibration of 
molecular water~\cite{farzadnia2018mechanical}. The band approximately 1580-1650 cm$^{-1}$ region is mainly associated with the bending vibration of molecularly adsorbed water (H-O-H), it although contributes from RHA and its containing composites~\cite{farzadnia2018mechanical}. The presence of CaCO$_3$ is confirmed from the carbonate related band near 1415-1426 cm$^{-1}$ and 870-876 cm$^{-1}$ are attributed to carbonate vibration~\cite{tulashie2021production}. The bands in the range of 1080--1120~cm$^{-1}$ are associated with overlapping contributions from silica, silicate and sulfate-containing phases, whereas those near 950--970~cm$^{-1}$ are consistent with Si--O stretching vibrations in silicate hydration products. The band near 440--460~cm$^{-1}$ is attributed to silicate bending vibrations~\cite{khan2020effective}. Also, The peak between 440-460 cm$^{-1}$ shows the stretching vibration of Si-O bands which attributes the C-S-H with curing age~\cite{khan2020effective}. 
The incorporation of SP modifies the relative intensities of the characteristic hydroxyl, silicate 
and carbonate bands, as shown in Fig.~\ref{fig5}(c,d). These changes may reflect modifications in particle dispersion and the local bonding environment during hydration. The observations are qualitatively consistent with the relatively compact microstructure of the SP-containing composites~\cite{zhu2023effect}.\\
\subsubsection{Thermogravimetric analysis}
Fig.~\ref{figS6} presents the thermogravimetric curves of OPC, RHA and OR25. OPC exhibits a relatively higher mass loss than RHA and OR25 over the investigated temperature range. The mass loss in OPC may arise from the removal of adsorbed moisture, dehydration of sulfate-containing phases and decomposition of carbonate-containing constituents\cite{vieira2020effect}. The relatively lower mass loss of RHA is consistent with its prior thermal exposure during combustion, although contributions from adsorbed moisture and residual carbon cannot be excluded. OR25 exhibits a lower mass loss than OPC, reflecting the combined thermal response of its constituent materials.\\
\subsection{Lime reactivity test}
The lime reactivity test was performed to assess the ability of RHA to react with hydrated lime. Reactive silica consumes Ca(OH)$_2$ in the presence of water to form calcium silicate hydrate. The compressive strength of the lime--RHA specimen was recorded as 5.5~MPa after 10 days of curing, which was the above BIS standered  as per the IS 1727:1967~\cite{ash2003bureau}. This indicates that the ash retains some reactivity despite the presence of crystalline silica. However, the measured strength alone does not establish the extent of pozzolanic reaction in OPC-based composites.\\
\subsection{Physical and chemical properties}
The physicochemical properties of OPC and RHA-containing cement composites are summarized in 
Table~\ref{tab:Chemical_physical_properties_OPC and RHA based cement}. The residues retained on the 45 and 90~$\mu$m sieves vary with RHA content, while the Blaine specific surface area increases from 302~m$^2$kg$^{-1}$ for OPC to 340--365~m$^2$kg$^{-1}$ for the RHA-containing blends. The increased specific surface area, together with the porous morphology of RHA, may contribute to the higher water demand of the composites. The insoluble residue generally increases with RHA content, reaching 16.43\% for OR30, consistent with the increasing incorporation of silica-rich phases~\cite{sajedi2011effects}.\\
The normal consistency (NC) increases from 28 to 38\% with increasing RHA content, accompanied by a reduction in the initial setting time (IST) from 145 to 100~min and final setting time (FST) from 205 to 170~min. The higher water demand is consistent with the porous morphology and relatively high specific surface area of RHA. Moisture uptake by RHA particles may contribute to the earlier loss of workability and apparent stiffening of the paste~\cite{chen2016influence}. The IR, residue (45$\mu$ and 90 $\mu$), SSA, NC, IST and FST for OPC and OPC-RHA composites and SP added OPC-RHA composites are shown in Table~\ref{tab:Chemical_physical_properties_OPC and RHA based cement}.\\
The incorporation of SP restricts the increase in NC to 27--30\%, while increasing the setting times relative to the corresponding SP-free compositions. PCE-based SP promotes particle dispersion primarily through steric stabilization, reducing agglomeration and modifying the early hydration behaviour of cement~\cite{msinjili2017effect,wilson2014workability}. These observations indicate that SP compensates, to a considerable extent, for the increased water demand associated with RHA incorporation.\\
\begin{table*}[htbp]
\centering
\caption{Chemical and Physical properties of OPC and RHA based Cement}
\label{tab:Chemical_physical_properties_OPC and RHA based cement}
\begin{tabular}{cccccccc}
\hline
Cement type & Insoluble residue & Residue, & Residue, & SSA & NC & IST & FST \\
     & (\%) & 45~$\mu$m (\%) & 90~$\mu$m (\%) & (m$^2$~kg$^{-1}$) & (\%) & (min) & (min) \\
\hline
OPC   & 2.8   & 12.12 & 0.96 & 302 & 28.00 & 145 & 205 \\
OPC+0.5\%SP & - & - & - &    -     & 27.00 & 150 & 210 \\
OR5   & 10.25 & 10.47 & 0.46 & 346 & 28.50 & 140 & 200 \\
OR5+0.5\%SP & - & - & - &    -     & 28.00 & 162 & 212 \\
OR10  & 11.82 & 9.2   & 0.79 & 352 & 28.50 & 130 & 190 \\
OR10+1.0\%SP & - & - & - &    -    & 28.00 & 165 & 210 \\
OR15  & 10.29 & 10.47 & 0.53 & 342 & 28.50 & 127 & 185 \\
OR15+1.5\%SP & - & - & - &    -    & 28.00 & 160 & 205 \\
OR20  & 14.57 & 13.56 & 1.2  & 365 & 32.50 & 125 & 184 \\
OR20+2.0\%SP & - & - & - &    -    & 28.00 & 170 & 218 \\
OR25  & 15.8  & 17.4  & 1.45 & 349 & 33.30 & 120 & 182 \\
OR25+2.5\%SP & - & - & - &    -    & 29.00 & 168 & 225 \\
OR30  & 16.43 & 16.43 & 1.67 & 340 & 38.00 & 100 & 170 \\
OR30+3.0\%SP & - & - & - &    -    & 30.00 & 175 & 228 \\

\hline
\end{tabular}
\end{table*}
\begin{figure*}
    \centering
    \includegraphics[width=1.0\linewidth]{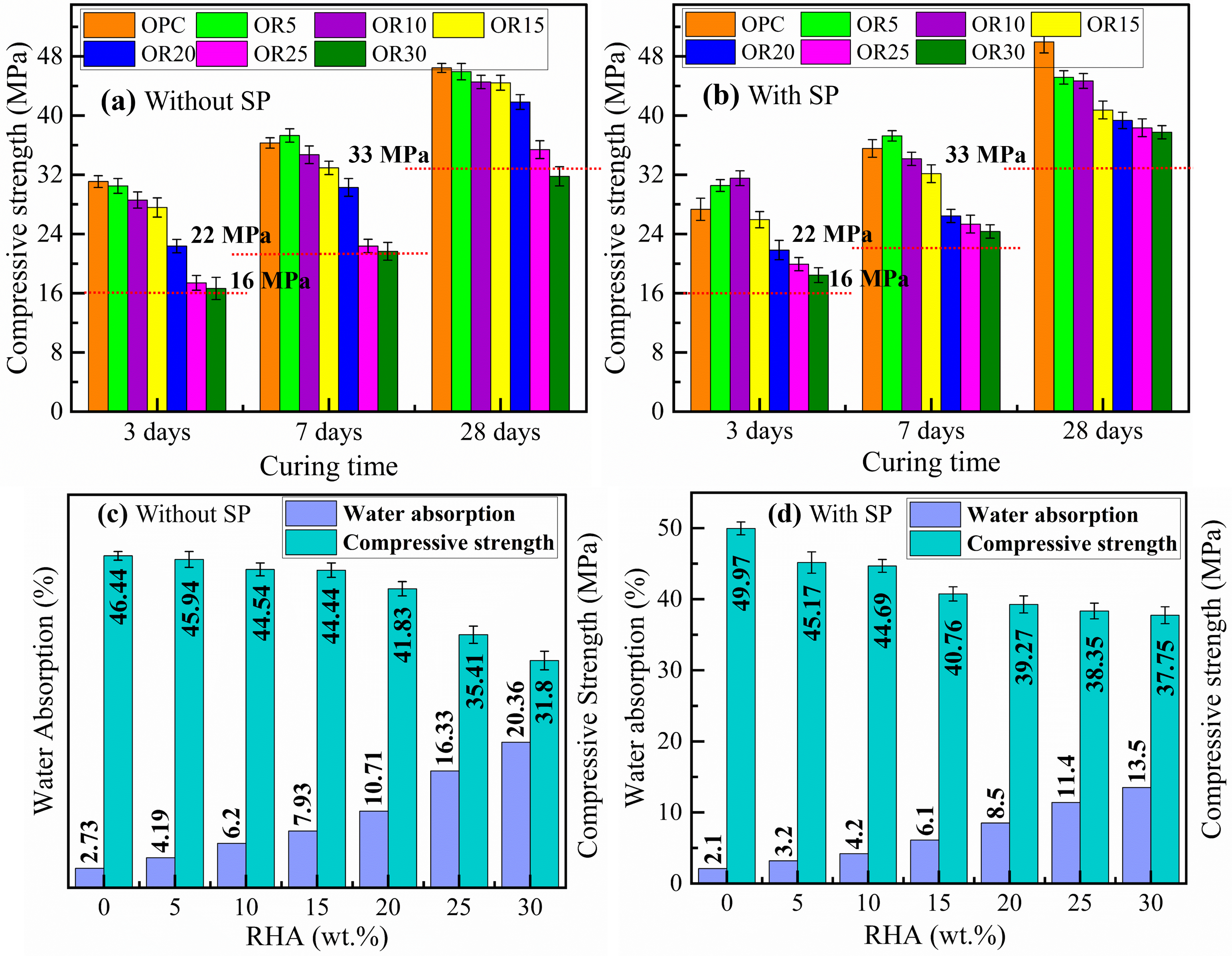}
    \caption{Compressive strength of (a) OPC and OR5 - OR30 without SP, (b) OPC and OR5- OR30 with SP, after 3, 7 and 28 days. Dotted line shows the minimum compressive strength As per IS 269:2015 and IS 1489 (part-1), (c-d) Relation between water absorption and compressive strength after 28 days of curing age without SP and with SP.}
    \label{fig7}
\end{figure*}
\subsection{Compressive strength}
Fig.~\ref{fig7}(a,b) presents the compressive strength of OPC and RHA-containing mortar specimens after 3, 7 and 28 days of curing, without and with SP, respectively. The compressive strength of OPC increases from 31.09 to 36.31 and 46.44~MPa after 3, 7 and 28 days of curing, respectively. In the absence of SP, the 28-day compressive strength decreases with increasing RHA content, whereas 
the water absorption increases from 2.73 to 20.36\% (Fig.~\ref{fig7}(c)). The reduction in compressive 
strength may be attributed to the combined effects of clinker dilution, increased water-to-binder ratio and the porous morphology of RHA. Unlike highly reactive amorphous RHA, which can contribute to secondary C-S-H formation and pore refinement~\cite{zareei2017rice,endale2022rice}, the presence of 
crystalline silica in the industrial RHA is expected to limit its pozzolanic contribution.\\
To contextualize the reduction in compressive strength with increasing RHA content, the measured strength was compared with a simple linear dilution baseline,
\begin{equation}
f_{c,\mathrm{dil}}=(1-r)f_{c,\mathrm{OPC}},
\label{eq:dilution}
\end{equation}
where $r$ is the mass fraction of RHA replacing OPC and $f_{c,\mathrm{OPC}}$ is the compressive strength of the reference OPC mortar. A normalized strength efficiency ($\eta$) was defined as
\begin{equation}
\eta=\frac{f_{c,\mathrm{RHA}}}
{(1-r)f_{c,\mathrm{OPC}}}.
\label{eq:eta}
\end{equation}
The values of $\eta$ obtained for OR5, OR10, OR15, OR20, OR25 and OR30 are approximately 1.04, 1.07, 
1.13, 1.13, 1.02 and 0.98, respectively. The higher strength retention at intermediate replacement levels may arise from physical filling, heterogeneous nucleation and a possible contribution from reactive silica. Interestingly, the measured compressive strength of OR25 (35.41~MPa) is close to the value estimated from linear dilution (34.83~MPa). At 30~wt.\% replacement, the strength falls slightly below the dilution baseline, suggesting that the adverse effects of increased water demand and accessible porosity outweigh the possible filler-related benefits. Nevertheless, the linear dilution baseline represents a simplified empirical comparison rather than a direct measure of pozzolanic 
reactivity.
To compensate for the increased water demand associated with RHA incorporation, SP was introduced into the cement composites. Its beneficial effect on compressive strength is particularly evident at higher RHA replacement levels. The nominal water-to-binder ratio of the mortar increases from 0.40 for OPC to 0.50 for OR30, whereas that of OR30 containing SP decreases to 0.42. Consequently, the 28-day compressive strength of OR30 increases to 37.75~MPa. The recovery of mechanical performance may primarily be attributed to the water-reducing and dispersing action of SP, which promotes particle packing and reduces the formation of excess capillary voids ~\cite{kanthe2021effect, wilson2014workability}.\\
The incorporation of SP reduces water absorption across the investigated compositions, as shown in 
Fig.~\ref{fig7}(d). In particular, the water absorption of OR30 decreases from 20.36 to 13.5\%, corresponding to a reduction of approximately 34\%. The reduced water absorption is consistent with the lower water-to-binder ratio and relatively compact microstructure of the SP-containing composites. 
Similar reductions in water absorption and capillary porosity in RHA-containing cementitious systems 
have been reported in the literature~\cite{kanthe2021effect,ramasamy2012compressive}. Nevertheless, the water absorption of the RHA-containing composites remains higher than that of OPC, indicating 
the persistent influence of the porous RHA particles and associated microstructural heterogeneity.\\
\begin{table*}[htbp]
\centering
\caption{Compressive strength and water absorption with RHA based composites.}
\small
\setlength{\tabcolsep}{4pt}

\begin{adjustbox}{max width=\textwidth}
\label{tab:Compressive strength_water absoption}
\begin{tabular}{ccccccc}
\hline
Cement & specimen & RHA & Combution & Compressive & Water & reference \\
type & type & (\%) &  condition & strength & absorption & \\
\hline
P.O-II & Concrete & 25\% & Controlled (800$^\circ$) & Increases 6.8\% &   ~3\% & \cite{zareei2017rice} \\
OPC & Concrete & 20\% & Controlled  & increases 3.28\% & - & \cite{hasan2022integration}\\
OPC & Concrete & 15\% & Controlled (600-700$^\circ$C) &  ~40 MPa with SF &  5.1\% & \cite{singh2025optimization} \\
OPC & Brick agg. concrete & 25\% & Controlled & increase 6.64\% &  40.7\% & \cite{noaman2022strength}\\
OPC & Concrete & 20\% & Controlled & increases & reduces & \cite{givi2010assessment}\\
CEM-I 42.5 & Concrete & 25\% & Controlled & 45 MPa & - & \cite{kaplan2021microstructure}\\
P.O-42.5 & Mortar & 15\% & Controlled (600-700$^\circ$C) & increase (113.4\%) & 11.57\% & \cite{he2024influence}\\
OPC & Earth block & 10\% & Controlled (600$^\circ$C) & - & reduces & \cite{paul2023potential}\\
OPC & Cement paste & 30\% & Controlled (500-750$^\circ$C) & - & - & \cite{de2010rice}\\
OPC & Cement mortar (waste glass) & 10\% & Controlled (700$^\circ$C) & increases 17.5\% & 15.5\% & \cite{younes2018utilization} \\
OPC-43 & Cement and mortar & 30\% & Uncontrolled (500$^\circ$C) & 31.80 MPa (without SP) & 20.36\% & This work \\
OPC-43 & Cement and mortar & 30\% & Uncontrolled (500$^\circ$C) & 37.75 MPa (with SP) & 13.5\% & This work \\
\hline
\end{tabular}
\end{adjustbox}
\end{table*}
Table~\ref{tab:Compressive strength_water absoption} compares the mechanical performance and water 
absorption of the present composites with those reported for RHA-containing cementitious materials 
in the literature. Although direct quantitative comparison is limited by differences in combustion 
conditions, mix proportions and specimen types, the present results demonstrate the potential of 
industrial RHA for substantial OPC replacement without additional thermal or chemical treatment.
\subsection{Electrical transport properties}
\subsubsection{Electrical resistivity}
\begin{figure*}
    \centering
    \includegraphics[width=0.95\linewidth]{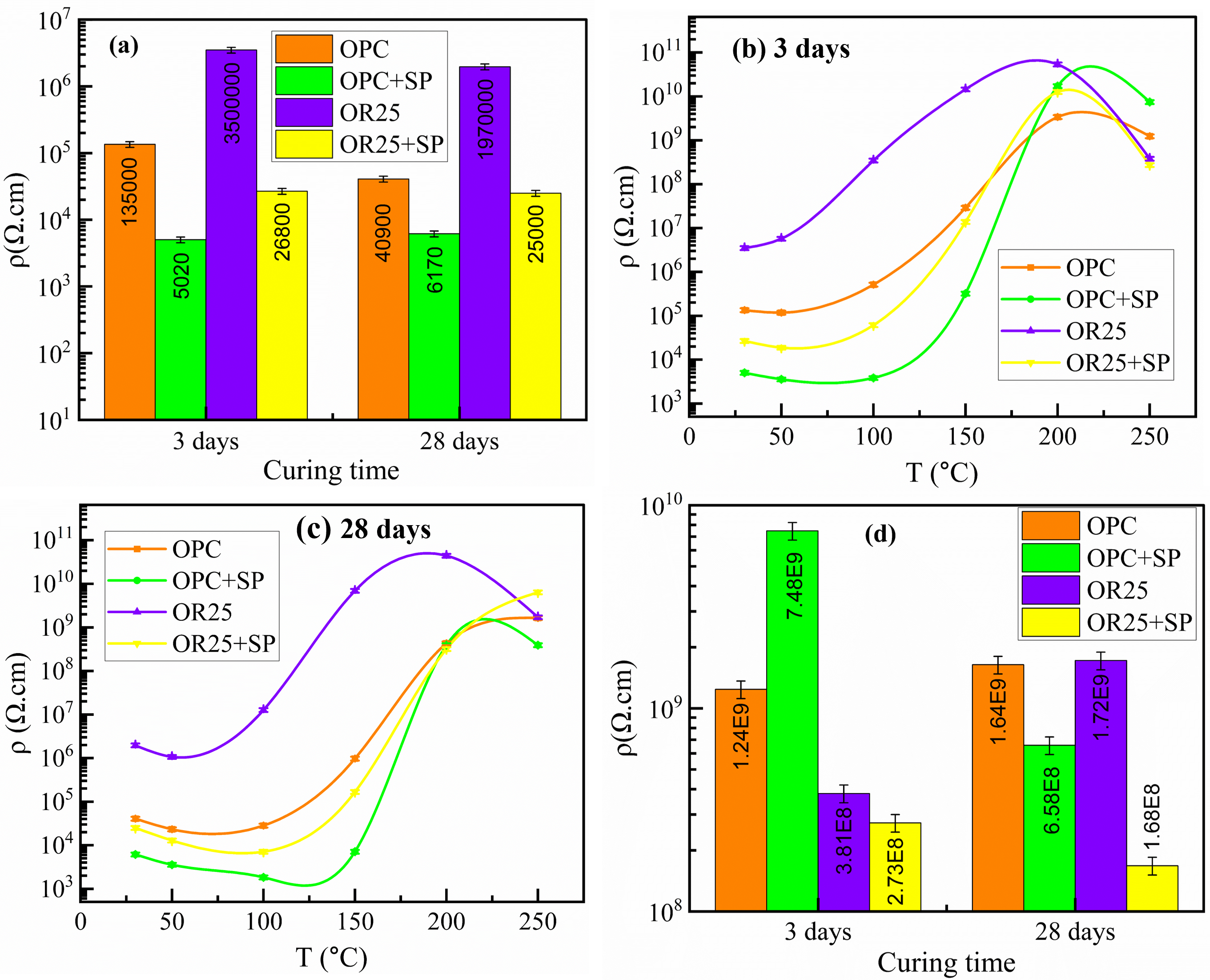}
    \caption{Electrical resistivity of OPC and OR25, with and without SP: (a) wet condition after 3 and 28 days of curing, (b,c) temperature-dependent resistivity after 3 and 28 days of curing, respectively, and (d) resistivity following thermal treatment at 250~$^\circ$C.}
    \label{fig8}
\end{figure*}

Electrical transport in cementitious materials is predominantly governed by the migration of dissolved ionic species (K$^+$, Na$^+$ and OH$^-$) through the interconnected water-filled pores. The electrical resistivity ($\rho$) therefore depends on the pore-solution chemistry, moisture content, pore connectivity and tortuosity of the conduction pathways \cite{Spragg2013,Snyder2003,Christensen1994}. Fig.~\ref{fig8}(a) presents the variation in $\rho$ for OPC and OR25, with and without SP, after 3 and 28 days of curing under wet conditions. The $\rho$ of OPC decreases from 135 to 40.9 k$\Omega\cdot$cm, whereas that of OR25 decreases from 3500 to 1970 k$\Omega\cdot$cm with increasing curing age. Although continued hydration generally restricts ionic transport through progressive pore refinement, the 
observed reduction in $\rho$ with curing age suggests that changes in moisture distribution, ionic 
concentration and electrode-interface contributions may also influence the measured electrical response
~\cite{Spragg2013,Snyder2003}. Interestingly, despite the higher water absorption of OR25 (Fig.~\ref{fig7}(c)), its $\rho$ remains substantially higher than that of OPC. In conventional RHA-based cement composites, the enhancement in $\rho$ is generally attributed to the pozzolanic reaction and subsequent refinement of the capillary pore structure~\cite{Gastaldini2009}. However, considering the presence of crystalline silica in the RHA used in the present study, the contribution of pozzolanic reaction to the observed enhancement in $\rho$ remains uncertain. The incorporation of relatively resistive silica-rich particles, clinker dilution and possible changes in pore-solution chemistry may collectively restrict ionic transport. Further, the porous morphology of RHA, as evident from Fig.~\ref{fig3}(e), may facilitate moisture retention within the intraparticle pores without necessarily contributing to long-range ionic conduction. Thus, the simultaneous enhancement in water absorption and $\rho$ suggests that water uptake alone does not determine the electrical response. Rather, the measured $\rho$ reflects the combined contributions of pore connectivity, moisture distribution and pore-solution chemistry.\\
The incorporation of SP significantly reduces $\rho$ for both OPC and OR25 under wet conditions. This may be associated with the improved dispersion of cement and RHA particles, redistribution of moisture and modification of the pore-solution chemistry arising from the reduced water-to-binder ratio. With increasing curing age, OPC+SP exhibits a marginal increase in $\rho$, whereas OR25+SP shows a slight reduction. However, the simultaneous variation in SP dosage and water-to-binder ratio prevents an independent identification of the contribution of SP to the observed electrical response. Nevertheless, OR25+SP retains a higher $\rho$ than OPC+SP, demonstrating the influence of RHA on the effective ionic transport.\\
Fig.\ref{fig8}(b-c) show the temperature-dependent $\rho$ of OPC and OR25, with and without SP, after 3 and 28 days of curing, respectively. The observed temperature dependence arises from the competing contributions of thermally activated ionic transport and progressive moisture removal. While an increase in temperature enhances ionic mobility, the evaporation of free and physically adsorbed water disrupts the continuous ionic conduction pathways, resulting in a substantial increase in $\rho$ \cite{Spragg2013}. At elevated temperatures, partial dehydration of hydration products, particularly AFt and C-S-H, may further contribute to the enhancement in $\rho$. The reduction in $\rho$ observed for some compositions beyond approximately 200--230~$^\circ$C may be associated with thermally activated charge transport through the residual conducting regions.\\
Fig.~\ref{fig8}(d) presents the $\rho$ of the composites following thermal drying at 250~$^\circ$C. The $\rho$ values are several orders of magnitude higher than those obtained under wet conditions, highlighting the substantial contribution of moisture-assisted ionic conduction. Partial dehydration of the hydration products during thermal treatment may also contribute to the observed enhancement in $\rho$. Interestingly, after 28 days of curing, OPC and OR25 exhibit comparable $\rho$ under thermally dried conditions, despite the substantially higher wet-state $\rho$ of OR25. This observation suggests that the enhancement in $\rho$ upon RHA incorporation is primarily associated with modifications in the aqueous ionic conduction network rather than solely with the intrinsically resistive nature of crystalline silica.\\
\subsubsection{Impedance response}
\begin{figure*}
    \centering
    \includegraphics[width=0.98\linewidth]{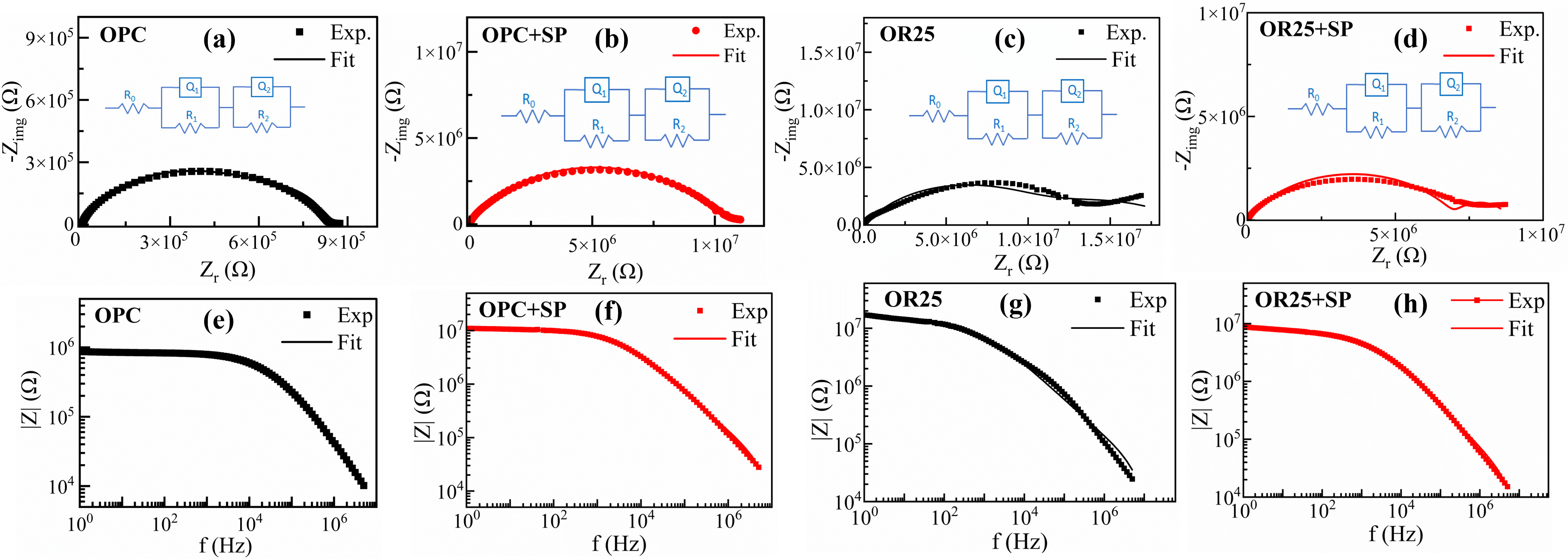}
    \caption{Nyquist plots of (a) OPC, (b) OPC+SP, (c) OR25 and (d) OR25+SP after 28 days of curing. 
(e--h) Corresponding frequency-dependent impedance modulus ($|Z|$). The insets show the equivalent 
electrical circuits employed for fitting the experimental impedance spectra.}
    \label{fig9}
\end{figure*}

To further understand the electrical transport behaviour of the cement composites, impedance spectroscopy was performed after 28 days of curing. Fig.~\ref{fig9}(a-d) present the Nyquist spectra of OPC and OR25, with and without SP, whereas the corresponding frequency-dependent impedance modulus ($|Z|$) is shown in Fig.~\ref{fig9}(e-h). The depressed semicircular arcs observed for all the composites indicate non-Debye-type relaxation, which is generally associated with the heterogeneous distribution of hydration products, pore sizes and interfacial polarization in cementitious materials~\cite{Christensen1994, Song2000}. The experimental impedance spectra were fitted using an 
equivalent electrical circuit consisting of a series resistance ($R_s$) and two parallel resistance--constant phase element ($R$--CPE) combinations connected in series, as shown in the insets of Fig.~\ref{fig9}(a-d). The impedance of the equivalent circuit is expressed as
\begin{equation}
Z^*(\omega)=R_s+
\frac{R_1}{1+R_1Q_1(j\omega)^{n_1}}+
\frac{R_2}{1+R_2Q_2(j\omega)^{n_2}},
\end{equation}
where $R_s$ represents the series resistance, $R_i$ denotes the resistance associated with the respective relaxation contribution, $Q_i$ is the CPE coefficient and $n_i$ ($0<n_i\leq1$) describes the deviation from ideal capacitive behaviour. For $n_i=1$, the CPE reduces to an ideal capacitor. The incorporation of CPEs accounts for the distribution of relaxation times arising from microstructural and electrical heterogeneity~\cite{Christensen1994,Hirschorn2010}.\\
The incorporation of RHA in OPC results in a considerable increase in the impedance, from the order of $10^6$ to $10^7$~$\Omega$, consistent with the higher wet-state electrical resistivity of OR25 (Fig.~\ref{fig8}(a)). The enhancement in impedance upon RHA incorporation may arise from the combined effects of clinker dilution, relatively resistive silica-rich regions and modification of the moisture-assisted ionic conduction pathways. This interpretation is consistent with the electrical 
resistivity measurements and the heterogeneous microstructure observed in Fig.~\ref{fig3}.\\
As shown in Figs.~\ref{fig9}(e-h), $|Z|$ exhibits a nearly frequency-independent behaviour in the low-frequency region, followed by a continuous decrease with increasing frequency. While the low-frequency response is predominantly governed by the effective resistive contribution, the decrease in $|Z|$ at higher frequencies is associated with the increasing contribution of capacitive pathways within the heterogeneous cement matrix~\cite{Christensen1994,Song2000}. Although the higher impedance of OR25 is qualitatively consistent with the electrical resistivity measurements, the contrasting response of OPC upon SP addition may arise from differences in moisture content and electrode polarization during DC 
and AC measurements~\cite{Ford1995,Spragg2013}. Overall, the impedance response further suggests that the incorporation of uncontrolled-combustion RHA modifies the effective ionic transport network within the hydrated cement matrix.
\section{Conclusion}
The present study demonstrates the potential utilization of industrial RHA generated under uncontrolled combustion conditions as a clinker-reducing filler in Portland cement. Structural characterization reveals the presence of cristobalite and quartz in RHA, while the lime reactivity test indicates that the ash retains some reactivity despite the presence of crystalline silica. Increasing RHA content increases normal consistency from 28 to 38\%, insoluble residue from 2.8 to 16.43\% and water absorption from 2.73 to 20.36\%, reflecting the increased water demand and porous characteristics 
of RHA. OR25 exhibits a 28-day compressive strength of 35.41~MPa, close to the value estimated from a simple linear dilution baseline (34.83~MPa). The incorporation of SP enables 30~wt.\% RHA replacement with a compressive strength of 37.75~MPa, accompanied by a reduction in water absorption to 13.5\%.
Electrical resistivity and impedance measurements reveal substantial modifications in the effective ionic transport characteristics upon RHA incorporation. The comparable resistivity of OPC and OR25 following thermal treatment highlights the important contribution of moisture-assisted ionic conduction to the observed electrical response. The results support the potential use of untreated industrial RHA as a clinker-reducing filler where the associated strength and water-absorption trade-offs are acceptable.
\section*{Conflicts of interest}
There are no conflicts to declare.
\section*{Acknowledgements}
Mohammad Irshad Ansari acknowledge Ministry of Education for Financial support. Authors also thank J K Lakshmi Cement Durg and CIF IIT Bhilai for providing the experimental facility for this work.\\

\section*{Data Availability Statement}
Data for the manuscript will be made available upon reasonable request from the corresponding author. \\
\section*{Authors Contribution}
\textbf{I.A.}: Methodology, Data curation, Formal Analysis, Writing original draft; \textbf{A.K.}: Conceptualization, Validation, Formal Analysis, Supervision, Writing Review and Editing; \textbf{R.P.}: Conceptualization, Visualization, Supervision, Writing Review and Editing. All the authors reviewed the manuscript.\\

\section*{Supplementary Information}

The Supplementary Information contains sample preparation for cement paste specimen for electrical measurements, mortar for compressive strength measurement and Thermogravimetric analysis for OPC, RHA and OR25.

\bibliographystyle{elsarticle-num}
\bibliography{ref}

\clearpage

\clearpage
\onecolumngrid


\begin{center}

{\Large\bfseries Supplementary Information}

\vspace{0.5cm}

{\large\bfseries Direct utilization of uncontrolled-combustion
rice husk ash as a clinker-reducing filler in Portland cement}

\vspace{0.4cm}

Mohammad Irshad Ansari, Ashutosh Kumar$^{*}$ and Rajiv Prakash$^{*}$

\vspace{0.2cm}

\textit{Functional Materials Laboratory, Department of Materials Science and Metallurgical Engineering,
Indian Institute of Technology Bhilai, Chhattisgarh 491002, India}

\vspace{0.2cm}

$^{*}$Email: ashutosh@iitbhilai.ac.in,
rajivprakash@iitbhilai.ac.in

\end{center}

\vspace{0.5cm}


\setcounter{section}{0}
\setcounter{subsection}{0}
\setcounter{figure}{0}
\setcounter{table}{0}
\setcounter{equation}{0}

\renewcommand{\thesection}{S\arabic{section}}
\renewcommand{\thefigure}{S\arabic{figure}}
\renewcommand{\thetable}{S\arabic{table}}
\renewcommand{\theequation}{S\arabic{equation}}

\renewcommand{\theHsection}{S\arabic{section}}
\renewcommand{\theHfigure}{S\arabic{figure}}
\renewcommand{\theHtable}{S\arabic{table}}
\renewcommand{\theHequation}{S\arabic{equation}}

\section{Sample preparation details}

The detailed sample preparation of cement paste and mortar specimens containing different amounts of RHA, with and without superplasticizer (SP), are presented in Table~\ref{tab:Mix proportion of sample}.
\begin{table}[htbp]
\centering
\caption{Mix proportions of cement paste specimens used
for electrical measurements and mortar specimens used
for compressive strength measurements, with and without
superplasticizer.}
\label{tab:Mix proportion of sample}

\small
\setlength{\tabcolsep}{5pt}
\renewcommand{\arraystretch}{1.1}

\begin{tabular}{cccccccc}
\hline
Sample & \multicolumn{2}{c}{OPC} &
\multicolumn{2}{c}{RHA} & Sand & Water & SP \\
code & (\%) & (g) & (\%) & (g) & (g) & (mL) & (mL) \\
\hline

\multicolumn{8}{c}{\textbf{Cement paste specimens
for electrical measurements}} \\
\hline
\multicolumn{8}{l}{\textit{Without SP}} \\
OPC  & 100 & 100 & 0  & 0  & 0 & 28    & 0 \\
OR5  & 95  & 95  & 5  & 5  & 0 & 28.5  & 0 \\
OR10 & 90  & 90  & 10 & 10 & 0 & 28.5  & 0 \\
OR15 & 85  & 85  & 15 & 15 & 0 & 28.5  & 0 \\
OR20 & 80  & 80  & 20 & 20 & 0 & 32.5  & 0 \\
OR25 & 75  & 75  & 25 & 25 & 0 & 33.25 & 0 \\
OR30 & 70  & 70  & 30 & 30 & 0 & 38    & 0 \\
\hline

\multicolumn{8}{l}{\textit{With SP}} \\
OPC  & 100 & 100 & 0  & 0  & 0 & 27 & 0.13 \\
OR5  & 95  & 95  & 5  & 5  & 0 & 28 & 0.14 \\
OR10 & 90  & 90  & 10 & 10 & 0 & 28 & 0.28 \\
OR15 & 85  & 85  & 15 & 15 & 0 & 28 & 0.42 \\
OR20 & 80  & 80  & 20 & 20 & 0 & 28 & 0.56 \\
OR25 & 75  & 75  & 25 & 25 & 0 & 29 & 0.72 \\
OR30 & 70  & 70  & 30 & 30 & 0 & 30 & 0.90 \\
\hline

\multicolumn{8}{c}{\textbf{Mortar specimens
for compressive strength measurements}} \\
\hline
\multicolumn{8}{l}{\textit{Without SP}} \\
OPC  & 100 & 200 & 0  & 0  & 600 & 80   & 0 \\
OR5  & 95  & 190 & 5  & 10 & 600 & 81   & 0 \\
OR10 & 90  & 180 & 10 & 20 & 600 & 81   & 0 \\
OR15 & 85  & 170 & 15 & 30 & 600 & 81   & 0 \\
OR20 & 80  & 160 & 20 & 40 & 600 & 89   & 0 \\
OR25 & 75  & 150 & 25 & 50 & 600 & 90.5 & 0 \\
OR30 & 70  & 140 & 30 & 60 & 600 & 100  & 0 \\
\hline

\multicolumn{8}{l}{\textit{With SP}} \\
OPC  & 100 & 200 & 0  & 0  & 600 & 78 & 0.39 \\
OR5  & 95  & 190 & 5  & 10 & 600 & 80 & 0.40 \\
OR10 & 90  & 180 & 10 & 20 & 600 & 80 & 0.80 \\
OR15 & 85  & 170 & 15 & 30 & 600 & 80 & 1.20 \\
OR20 & 80  & 160 & 20 & 40 & 600 & 80 & 1.60 \\
OR25 & 75  & 150 & 25 & 50 & 600 & 82 & 2.05 \\
OR30 & 70  & 140 & 30 & 60 & 600 & 84 & 2.52 \\
\hline
\end{tabular}
\end{table}

\clearpage

\section{Thermogravimetric analysis}
\begin{figure}[htbp]
    \centering
    \includegraphics[width=0.65\linewidth]{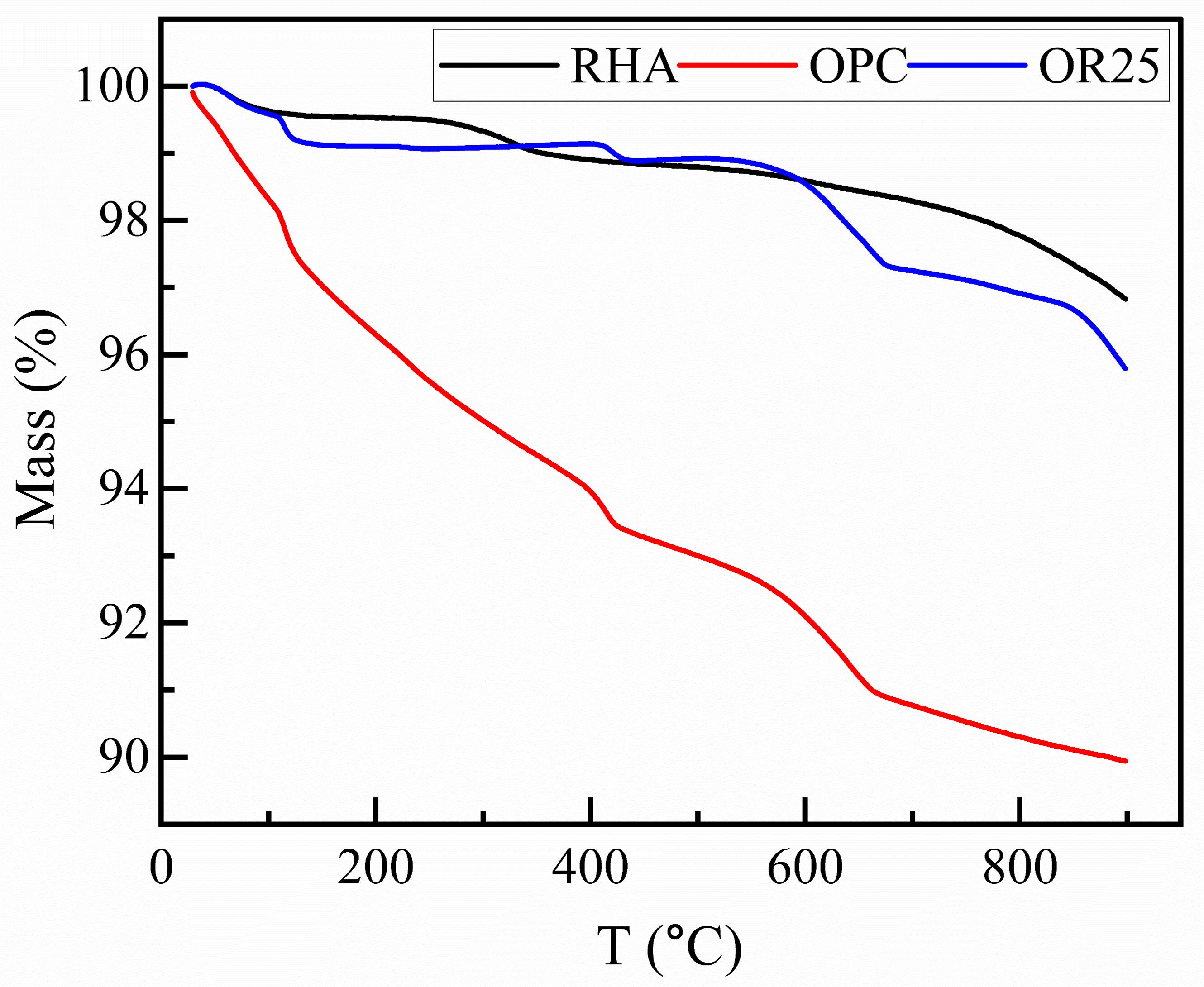}
    \caption{Thermogravimetric curves of OPC-43,
    industrial RHA and OR25.}
    \label{figS6}
\end{figure}

\clearpage


\end{document}